\pdfoutput=1
\documentclass[11pt, letterpaper]{article}
\usepackage[utf8]{inputenc}
\usepackage[strings]{underscore}
\usepackage{amsmath}
\usepackage{amssymb}
\usepackage{microtype}
\usepackage{graphicx}
\usepackage{xurl}
\usepackage[colorlinks=true,linkcolor=blue!60!black,citecolor=blue!60!black,urlcolor=blue!60!black]{hyperref}
\usepackage{geometry}
\usepackage{booktabs}
\usepackage{tabularx}
\usepackage[labelfont=bf]{caption}
\usepackage{multirow}
\usepackage[table]{xcolor}
\usepackage{pdflscape}
\usepackage{array}
\usepackage{makecell}
\usepackage{enumitem}
\usepackage{setspace}
\usepackage{etoolbox}
\AtBeginEnvironment{tabular}{\singlespacing}
\AtBeginEnvironment{tabularx}{\singlespacing}
\usepackage{flafter}
\usepackage[section]{placeins}

\usepackage[numbers,sort&compress]{natbib}

\title{\textbf{Geomechanical Behavior of Low-Modulus Epoxy Mortar for Wellbore Sealing: Extreme Plastic Flow and Constitutive Modeling}}

\author{Geng Niu, Manolis Veveakis, Laura E. Dalton\thanks{Corresponding author. \textbf{ORCID}: 0000-0002-3230-8128; \textbf{Email}: laura.dalton@duke.edu} \\[0.5em]
\small Duke University, Department of Civil and Environmental Engineering, Durham, NC, USA}

\date{}

\begin{document}
\maketitle

\begin{abstract}
Permanent wellbore barriers in plug and abandonment (P\&A) and carbon capture and storage (CCS) must accommodate downhole deformation without fracturing or leaking. However, conventional brittle cementitious materials tend to develop microcracking and debonding under complex downhole thermo-mechanical stresses. This study investigates the mechanical behavior, pore structure evolution, and constitutive response of a low-modulus epoxy mortar across confining pressures of 0--30~MPa using cyclic triaxial testing, 3D X-ray micro-computed tomography, and pore-network modeling. Experimental results show a confinement-controlled transition from brittle shear cracking at 0~MPa to continuous ductile plastic flow at 10--30~MPa, sustaining mean peak deviatoric stresses up to $49.40$~MPa and axial strains up to 30\% without macrocrack formation. Under cyclic loading, the modulus remains stable, and energy dissipation follows a universal power law with the normalized stress ratio, demonstrating substantial mechanical energy absorption through plastic deformation without modulus collapse. Micro-CT and pore-network analyses reveal that while low confinement ($10$~MPa) increases pore connectivity, higher confinement ($\ge 20$~MPa) compacts porosity from $11.39\%$ to $1.96\%$, reduces total throat area by $69.5\%$ relative to the unloaded reference, and restricts the average coordination number to $0.95$--$0.96$, effectively isolating residual pores. Furthermore, a confinement-dependent stress--strain model accurately reproduces both unconfined pre-peak and confined ductile flow envelopes across confining pressures. These findings demonstrate that low-modulus epoxy mortar combines large deformability with high-confinement pore closure, providing a promising material foundation for subsurface wellbore isolation.
\end{abstract}

\vspace{0.8em}
\noindent\textbf{Keywords:} Epoxy mortar; Wellbore sealing; Triaxial compression; Plastic flow; Pore-network modeling; Constitutive modeling

\vspace{1em}
\section{Introduction}

The global inventory of aging oil and gas wells presents a substantial long-term abandonment and greenhouse gas leakage challenge. In the US Gulf of Mexico, approximately 34,400 wells had been drilled by 2020, but only 44\% had been plugged prior to abandonment; about 19,200 wells remained to be treated, and 71\% of the inventory was more than 40 years old \cite{aslani_additive_2022}. Wells that are unsealed or inadequately sealed can provide pathways for methane, brine, and other formation fluids, contributing to greenhouse-gas emissions~\cite{epa2024inventory}, saltwater contamination, and risks to groundwater and human health~\cite{shaheen2022methane,kang2023environmental}. Durable, permanent barriers are therefore required not only to complete plugging and abandonment (P\&A), but also to preserve isolation as downhole conditions evolve over the post-abandonment lifecycle.

Wellbore integrity is equally vital for carbon capture and storage (CCS). Injection-induced pore-pressure changes can produce deformation and stress redistribution in the reservoir and surrounding formations \cite{rutqvist_geomechanics_2012}. Simultaneously, exposure to large volumes of supercritical CO$_2$ (scCO$_2$) and carbonic brine poses severe chemical degradation risks to barrier materials \cite{zhang_review_2011}. Securing long-term containment integrity therefore demands wellbore barriers capable of accommodating intense injection-induced geomechanical stress disturbances while providing durable resistance to aggressive chemical attack.

These applications impose simultaneous mechanical, hydraulic, thermal, and chemical demands~\cite{philippacopoulos_structural_2002,wigand_geochemical_2009,norsok_d010_2013}. Beyond controllable rheology and pumpability required for placement, the Norwegian standard, NORSOK D-010, specifies well-barrier materials should preserve extremely low permeability, dimensional stability, and durable bonding under cyclic downhole loads and aggressive chemical environments \cite{norsok_d010_2013}. Consequently, evaluating barrier suitability requires performance criteria far beyond traditional unconfined compressive strength: shear resistance under confinement, ductile damage tolerance to accommodate subsurface deformation, and the capability to suppress connected leakage pathways.

Conventional Portland cement-based materials are widely used for well cementing and permanent P\&A, but the brittle, low-tensile-strain response of the material limits the ability to tolerate pressure and temperature cycling, casing displacement, and differential movement throughout the lifecycle of the well~\cite{nelson2006well,zhang_review_2011,philippacopoulos_structural_2002}. Hydration shrinkage and volumetric deformation of cementitious materials caused by cyclic casing pressure and temperature can generate macroscopic fractures, distributed microcracks, and interfacial debonding~\cite{bois2011prevent,lecampion2011interface,aslani_additive_2022,zhang_review_2011}. Chemical exposure introduces further complexity. Experiments on fractured Portland cement exposed to brine and supercritical CO$_2$ have revealed extensive carbonation, alteration of calcium-bearing phases, and increasing relative permeability along pre-existing fractures, even where carbonate precipitation locally reduces matrix porosity \cite{wigand_geochemical_2009}. At temperatures above approximately 110\,°C, ordinary Portland cement can also undergo strength retrogression as C--S--H transforms toward denser $\alpha$-C$_2$SH \cite{aslani_additive_2022}. Consequently, despite its widespread industry use, conventional Portland cement remains fundamentally challenged to simultaneously satisfy all of these mechanical, thermal, and chemical demands under well-specific conditions \cite{kamali_bonding_2022}, motivating recent research into reinforced cementitious composites~\cite{massion2022graphene} and alternative non-Portland wellbore sealants~\cite{hajiabadi2024stability}.

Epoxy-based materials offer a different approach. Comparisons between a solid-free epoxy sealant and Class G cement indicate that epoxy can provide higher tensile strength and elongation at break, greater gas-breakthrough pressure, and improved resistance to cyclic pressure loading \cite{leng_exploring_2024}. Likewise, epoxy-based composite repair systems have demonstrated high ductility and enhanced crack resistance relative to brittle hydraulic binders~\cite{pang2022ultraductile}. These findings demonstrate that an epoxy system can combine injectability, adhesion, and deformation capacity with robust fluid-sealing performance.
Epoxy mortar extends this concept by binding fine mineral aggregates within a polymer matrix. The aggregate skeleton provides a load-bearing framework, while the polymer matrix transfers stress between particles, maintains cohesion, and permits local deformation. A triaxial compression study on construction-oriented epoxy polymer concrete at confining pressures of 0--15\,MPa has shown that increasing confinement changes the post-peak response from strain softening to pseudo-ductility and strain hardening, increases residual strength and deformability, and suppresses complete specimen fragmentation \cite{li_mechanical_2025}. These observations provide direct evidence that confinement can fundamentally alter the failure mode of an epoxy--aggregate composite.

However, these observations do not resolve critical uncertainties for deep wellbore applications. The prior work was focused on conventional stiff resin mixed with coarse gravel under moderate confinement, which cannot represent the stress states encountered in deep formations where confining pressures frequently reach 20--30\,MPa or greater. Furthermore, although thermosetting resins are generally recognized for their chemical inertness and stability against CO$_2$ attack compared to conventional Portland cement~\cite{aslani_additive_2022,khalifeh2020types,chukwuemeka2023comprehensive}, their mechanical performance and sealing integrity under high three-dimensional confinement remain poorly understood. Most critically, the geomechanical behavior of low-modulus epoxy mortar under elevated confining stresses has not been investigated. It remains entirely unestablished whether a compliant epoxy mortar accommodates extreme compressive deformation through distributed plastic flow and void compaction, or instead develops localized macro-fractures and connected microcrack networks that could evolve into fluid leakage pathways.

This study investigates the mechanical behavior and internal microstructural evolution of a low-modulus epoxy mortar under high confining pressures. Unconfined and cyclic triaxial compression tests are conducted at confining pressures of 0, 10, 20, and 30\,MPa, combined with X-ray micro-computed tomography (X-CT) to relate the macroscopic stress--strain response to internal void-structure evolution. The experiments are designed to determine how confinement governs strength, deformability, cyclic modulus stability, post-peak load-bearing capacity, and failure mode, and to elucidate internal void compaction and the reduction in pore connectivity under triaxial stress. A confinement-dependent triaxial constitutive model is subsequently formulated for epoxy mortar under high-confinement wellbore conditions, providing a calibrated framework to assess compliant barrier materials for permanent wellbore isolation.

\section{Methods}

\subsection{Raw materials and mix design}

The epoxy mortar was produced using Sikadur\textsuperscript{\textregistered}-21 Lo-Mod LV epoxy, SAKRETE Type I--II Portland cement, and F50 silica sand. Sikadur-21 Lo-Mod LV is a two-component, 100\% solids, moisture-tolerant epoxy binder, and properties of the epoxy binder are summarized in Table~\ref{tab:epoxy_properties}. Components A and B were combined following the manufacturer-specified volumetric ratio of 1:1. The mixed epoxy served as the binder, whereas the F50 sand and Portland cement constituted the solid particulate phase.

\begin{table}[htbp]
    \centering
    \caption{Properties of the epoxy.}
    \label{tab:epoxy_properties}
    \begin{tabular*}{0.75\textwidth}{@{\extracolsep{\fill}} l c}
        \toprule
        \textbf{Property} & \textbf{Value} \\
        \midrule
        Component A:B mixing ratio
            & 1:1 by volume \\
        Viscosity
            & $\sim$1,000~mPa\,$\cdot$s \\
        28-day compressive strength of neat epoxy
            & 63.4~MPa \\
        Pot life
            & $\sim$25~min \\
        \bottomrule
    \end{tabular*}
\end{table}

\begin{figure}[htbp]
    \centering
    \includegraphics[width=0.75\textwidth]{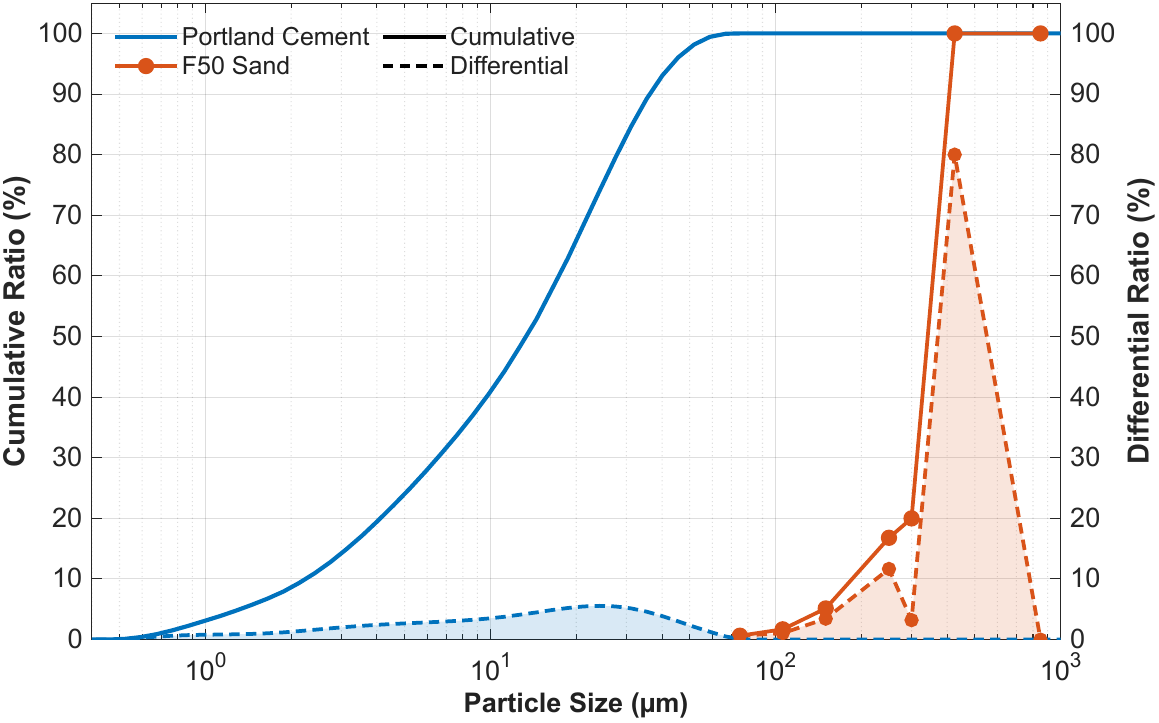}
    \caption{Particle size distributions of F50 silica sand and Portland cement.}
    \label{fig:particle_size_distribution}
\end{figure}

The particle size distributions of the F50 sand and Portland cement are presented in Figure~\ref{fig:particle_size_distribution}. The cement particle size distribution was measured by laser diffraction using a Mastersizer 3000 particle-size analyzer (Malvern Panalytical, UK), whereas the F50 sand was characterized by weight-based sieve analysis using sieve sizes of 0.075, 0.106, 0.150, 0.250, 0.300, 0.425, and 0.850~mm. Both measurements were performed in triplicate, and the mean distributions are reported. The sand distribution was concentrated predominantly in the 0.300--0.425~mm size interval, which accounted for approximately 80.0\% of the measured distribution. The substantially finer cement particles were incorporated to fill intergranular voids and improve the packing of the solid phase.

The mixture proportions are presented in Table~\ref{tab:mix_design}. The epoxy content represents the total mass of mixed Components A and B. The epoxy-to-solid mass ratio, calculated relative to the combined mass of sand and cement, was 0.178. No water was added to the mixture. Consequently, the Portland cement was included as a fine filler, and cement hydration was not considered a binding mechanism.

\begin{table}[htbp]
    \centering
    \caption{Mixture design of the epoxy mortar.}
    \label{tab:mix_design}
    \begin{tabular*}{\textwidth}{@{\extracolsep{\fill}} l c c c c}
        \toprule
        \textbf{}
        & \textbf{Mixed epoxy}
        & \textbf{F50 sand}
        & \textbf{Portland cement}
        & \textbf{Total} \\
        \midrule
        Mass (kg)
        & 295 & 1457 & 200 & 1952 \\
        Mass fraction (\%)
        & 15.1 & 74.6 & 10.2 & 100.0 \\
        \bottomrule
    \end{tabular*}
\end{table}

\subsection{Specimen preparation and curing}

Before mixing, all raw materials were conditioned at 20~$^{\circ}$C. The F50 sand and Portland cement were first dry-blended for 2~minutes (min) using a standard benchtop planetary mixer to obtain a homogeneous granular mixture. In a separate container, Components A and B of the epoxy binder were combined at a volumetric ratio of 1:1 and mixed for 2~min. Immediately after blending without dwell time, the mixed epoxy binder was added to the sand--cement mixture, followed by mixing for 5~min until the solid particles were uniformly coated and the mortar appeared homogeneous. The fresh mortar was then placed into cylindrical molds and consolidated by vibration to minimize entrapped air.

Cylindrical specimens measuring 38.1~mm (1.5~in.) in diameter and 76.2~mm (3~in.) in height were prepared. The specimens were initially cured in the molds for 24~h under ambient conditions at 20~$^{\circ}$C and 50\% relative humidity. After demolding, they were transferred to a curing chamber maintained at the same temperature and relative humidity for the remainder of the 28-day curing period. At the end of the curing period, the specimens were ground with sandpaper to remove surface irregularities and obtain flat, parallel loading surfaces.

\subsection{Triaxial mechanical testing}
\label{sec:triaxial_testing}

\begin{figure}[htbp]
    \centering
    \includegraphics[width=0.55\textwidth]{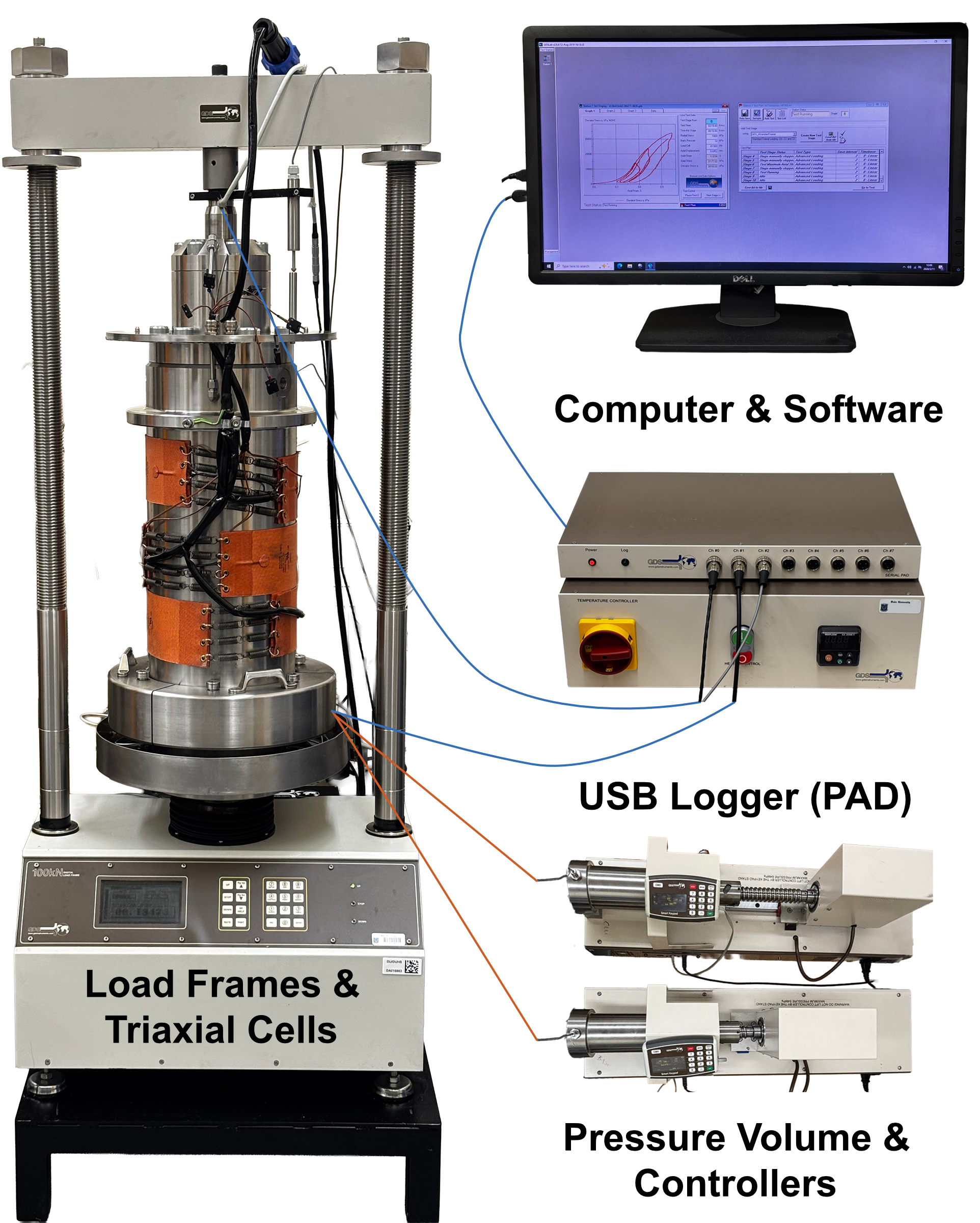}
    \caption{Environmental Triaxial Automated System (ETAS).}
    \label{fig:etassystem}
\end{figure}

Triaxial mechanical tests were performed using an Environmental Triaxial Automated System (ETAS; GDS Instruments, Hook, UK)~\cite{sari2022brittle}, as shown in Figure~\ref{fig:etassystem}. The apparatus has a maximum confining-pressure capacity of 64~MPa and an axial-load capacity of 100~kN, using silicone oil as the confining fluid. Cylindrical specimens measuring 38.1~mm (1.5~in.) in diameter and 76.2~mm (3~in.) in height (2:1 height-to-diameter ratio, consistent with standard triaxial core-testing practice~\cite{astm_d7012_2023}) were tested after 28~days of curing. Three replicate specimens were tested at each confining pressure.

Before testing, each specimen was enclosed in a rubber membrane to isolate it from the confining silicone oil and positioned concentrically between the loading platens. All drainage lines were kept closed, and no back pressure was applied.

No lateral or circumferential strain was measured during testing, and compressive stresses and strains are taken as positive according to geotechnical conventions. Axial shortening (\(\Delta L\)) was measured continuously using a linear variable differential transformer (LVDT), from which the ETAS control software computed axial strain relative to the measured initial specimen height \(H_0\) (\(\varepsilon_a = \Delta L / H_0\)). Simultaneously, using the measured deviator load \(P_d\), deviatoric stress \(q = \sigma_1 - \sigma_3 = P_d / A_c\) was automatically recorded via the standard constant-volume cylindrical area correction~\cite{astm_d2850_2023}, \(A_c = A_0 / (1 - \varepsilon_a)\), where \(A_0 = \pi D_0^2 / 4\) is the measured initial cross-sectional area, and \(\sigma_1\) and \(\sigma_3\) are the axial and radial principal stresses (\(\sigma_3\) equals the applied confining pressure). Accordingly, reported deviatoric stresses reflect this theoretical constant-volume area correction rather than direct measurements of current cross-sectional area.

Tests were conducted at confining pressures of \(\sigma_3=0\), 10, 20, and 30~MPa. For each confined test, confining pressure was ramped at a constant rate of 0.5~MPa/min until the prescribed value stabilized, after which deviatoric loading began while \(\sigma_3\) remained constant throughout testing. Both axial loading and unloading were performed under displacement control at a constant rate of 0.08~mm/min.

A stepwise cyclic loading--unloading protocol was adopted to characterize modulus evolution, residual deformation, strain recovery, and energy dissipation. The upper deviatoric stress bound was increased in 10~MPa increments; upon reaching each target stress, the specimen was unloaded to a lower stress threshold \(q_{\min}\) to maintain firm contact between the specimen, loading platens, and displacement transducer, and then reloaded directly to the next target level. For \(\sigma_3 = 0\), 10, and 20~MPa, the lower unloading threshold was set to \(q_{\min} = 1\)~MPa; at \(\sigma_3 = 30\)~MPa, \(q_{\min}\) was raised slightly to \(3\)~MPa to preserve reliable platen seating under higher confinement. Relative to the high stress magnitudes at 30~MPa confinement (peak deviatoric stress \(\sim 49.4\)~MPa), this 2~MPa threshold adjustment represents standard contact-retention practice and does not materially influence fitted modulus slopes or mechanical comparisons.

Across all confining pressures, one representative specimen was loaded to an axial strain of 30\% to capture the complete post-peak response and provide specimens for X-CT characterization, whereas the remaining two replicates were tested to approximately 20\% axial strain. Loading to 20\% strain was sufficient to capture the peak strength and steady-state plastic flow plateau while avoiding membrane puncture and excessive platen eccentricity under large lateral deformation.

\begin{figure}[htbp]
    \centering
    \includegraphics[width=\textwidth]{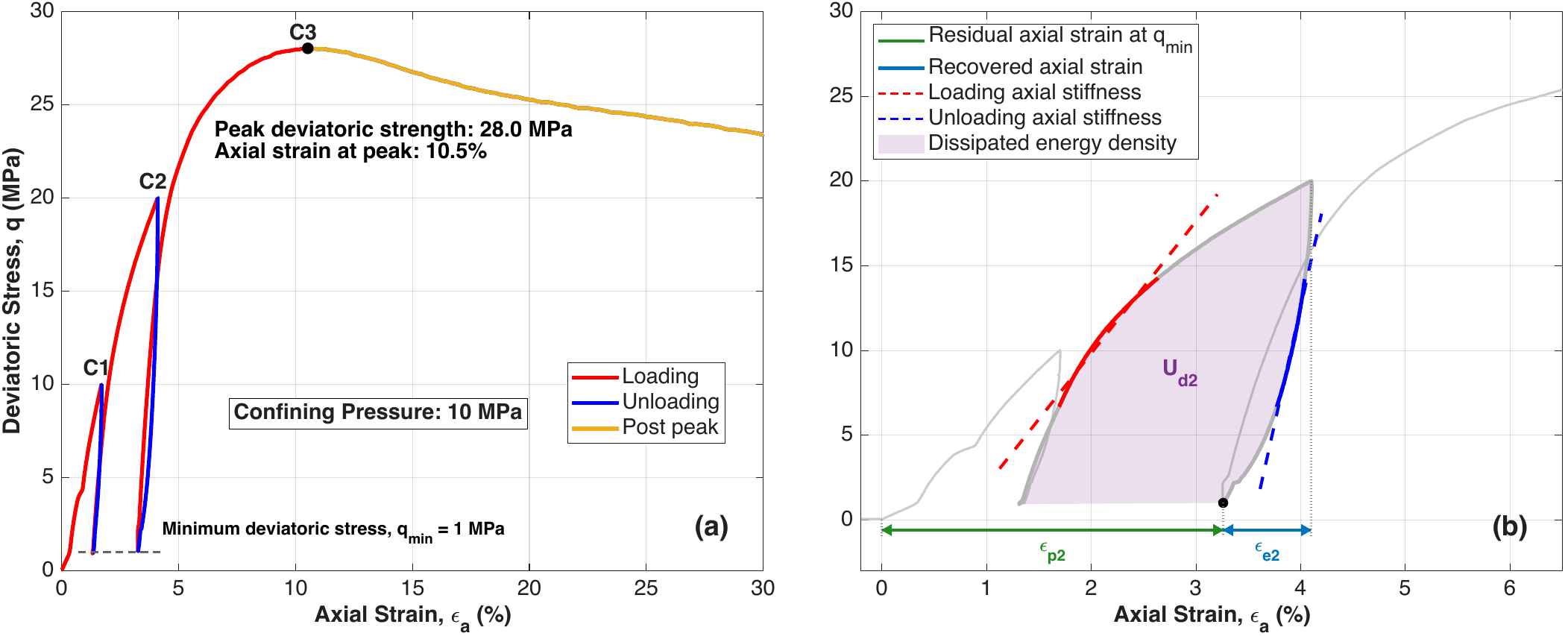}
    \caption{Cyclic triaxial loading procedure and parameter determination for a specimen tested at \(\sigma_3=10\)~MPa: (a) measured cyclic loading path and post-peak response; and (b) determination of loading and unloading axial moduli, residual and recovered axial strains, and dissipated energy density from cycle 2 (C2).}
    \label{fig:triaxial_loading_process}
\end{figure}

The representative cyclic loading path and parameter extraction procedure are illustrated in Figure~\ref{fig:triaxial_loading_process}. Each loading--unloading cycle comprised loading from the baseline stress \(q_{\min}\) to a target deviatoric stress \(q_{\max}\), followed by unloading back to \(q_{\min}\). The loading axial modulus (\(E_l\)) and unloading axial modulus (\(E_u\)) were determined by linear regression over the central 30--70\% interval of each loading and unloading stress range (Figure~\ref{fig:triaxial_loading_process}b). Only complete branches were included in the modulus analysis.

Because axial strain was not re-zeroed between consecutive cycles, the axial strain measured upon unloading to \(q_{\min}\) represents the cumulative plastic strain (\(\varepsilon_p\)), whereas the strain recovered during unloading represents the single-cycle elastic strain (\(\varepsilon_e = \varepsilon_{\max} - \varepsilon_p\)). The per-cycle dissipated energy density (\(U_d\)) was determined by numerically integrating the area of the hysteresis loop enclosed by the loading and unloading branches above the baseline stress \(q_{\min}\) (Figure~\ref{fig:triaxial_loading_process}b), following standard triaxial cyclic energy-partitioning analysis~\cite{meng2022effects}.

\subsection{X-ray computed tomography}
\label{sec:xct}

After triaxial testing, representative post-test specimens loaded to 30\% axial strain, together with an unloaded reference specimen, were scanned using a TESCAN UniTOM XL X-ray computed tomography system. The acquisition parameters are summarized in Table~\ref{tab:xct_parameters}.

\begin{table}[htbp]
\centering
\caption{X-ray computed tomography acquisition parameters.}
\label{tab:xct_parameters}
\begin{tabular*}{0.65\textwidth}{@{\extracolsep{\fill}} lc}
\toprule
\textbf{Parameter} & \textbf{Value} \\
\midrule
Scanner & TESCAN UniTOM XL \\
Tube voltage & 120~kV \\
Tube power & 18.7~W \\
Exposure time & 1750~ms \\
Voxel size & 18.75~\(\mu\)m \\
Beam filter & 1.5~mm Al \\
\bottomrule
\end{tabular*}
\end{table}

The reconstructed images were imported into Dragonfly~\cite{comet_dragonfly_2025} for three-dimensional (3D) visualization, pore/crack segmentation, and quantitative microstructural analysis. Owing to the finite X-CT voxel size of 18.75~$\mu$m, micropores and microthroats below this resolution limit cannot be resolved; accordingly, all subsequent microstructural observations, porosity measurements, and pore-network topological analyses strictly pertain to this X-CT imaging scale. For quantitative analysis, a cubic region of interest (ROI) measuring \(20\times20\times20\)~mm\(^3\) was extracted from the center of each specimen. The void phase was segmented using an Otsu thresholding algorithm~\cite{otsu1979threshold} to determine the three-dimensional porosity \(\phi_{\mathrm{XCT}}\).

To reduce computational cost, a central \(5\times5\times5\)~mm\(^3\) subvolume was cropped from the \(20\times20\times20\)~mm\(^3\) region of interest (ROI). 3D pore-network extraction was performed using the OpenPNM plugin~\cite{gostick_openpnm_2016} within Dragonfly~\cite{comet_dragonfly_2025} (\(\sigma=0.4\), \(R_{\max}=4\), and an edge tolerance of 0.1\%~\cite{gostick2017versatile}) to extract pore geometry parameters (pore count \(N_p\) and aspect ratio \(AR\)) alongside pore throat and network topology descriptors (throat count \(N_{\mathrm{th}}\), coordination number \(Z\), throat length \(L_{\mathrm{th}}\), and throat cross-sectional area \(A_{\mathrm{th}}\)). For the post-test specimen under unconfined compression (\(\sigma_3 = 0\)~MPa), the 3D spatial orientation of the primary shear fracture was fitted from the segmented crack volume, and a cross-section was extracted along its true dip direction to accurately measure the true shear failure angle.

\section{Results}

\subsection{Confinement-dependent triaxial response}
\label{sec:triaxial_response}

\subsubsection{Stress--strain response, peak strength, and cyclic modulus evolution}

\begin{figure}[htbp]
    \centering
    \includegraphics[width=0.85\textwidth]{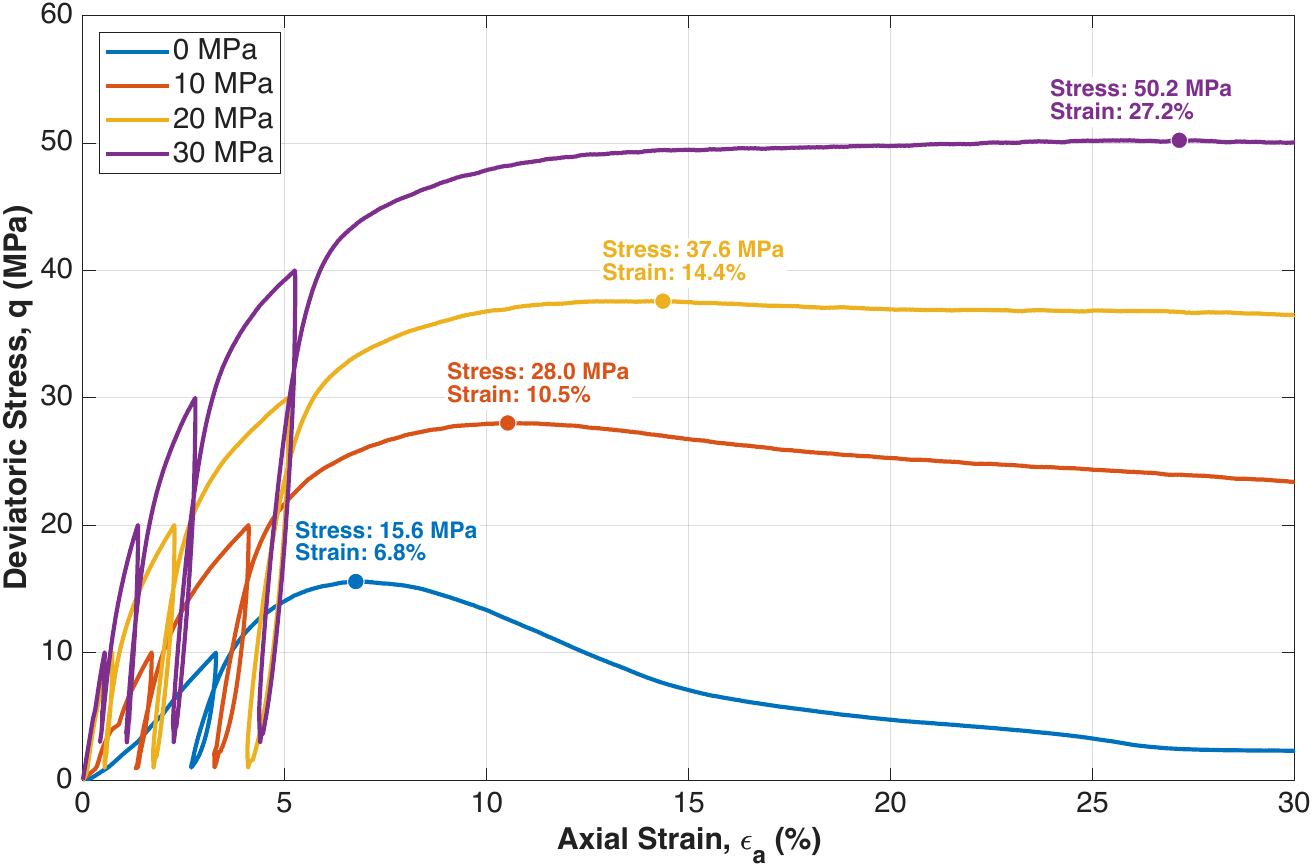}
    \caption{Representative stress--strain responses of the epoxy mortar under different confining pressures.}
    \label{fig:triaxial_test}
\end{figure}

Figure~\ref{fig:triaxial_test} compares representative stress--strain responses at the four confining pressures. Increasing confinement shifted the response toward higher stress levels and greater axial strain at peak stress. Across all replicate tests, the mean peak deviatoric stress increased from $14.37 \pm 1.11$~MPa under unconfined loading to $49.40 \pm 0.98$~MPa at \(\sigma_3=30\)~MPa, while the axial strain sustained prior to peak expanded from $7.03 \pm 0.27\%$ to $>20\%$ (reaching $27.15\%$ in specimen~S2; Table~\ref{tab:triaxial_peak_results}). Over the tested range, confining pressure systematically enhanced both the peak shear strength and the peak axial strain.

\begin{table}[htbp]
    \centering
    \caption{Peak mechanical response of all triaxial test specimens.}
    \label{tab:triaxial_peak_results}
    \begin{tabular*}{\textwidth}{@{\extracolsep{\fill}} cccc}
        \toprule
        \makecell{Confining pressure,\\ \(\sigma_3\) (MPa)} & \makecell{Specimen} & \makecell{Peak deviatoric stress,\\ \(q_{\mathrm{peak}}\) (MPa)} & \makecell{Axial strain at peak,\\ \(\varepsilon_{a}\) (\%)} \\
        \midrule
        \multirow{4}{*}{0}
            & S1 & 14.11 & 7.30 \\
            & S2 & 15.59 & 6.76 \\
            & S3 & 13.41 & 7.02 \\
            & \textit{Mean $\pm$ SD} & \textbf{14.37 $\pm$ 1.11} & \textbf{7.03 $\pm$ 0.27} \\
        \midrule
        \multirow{4}{*}{10}
            & S1 & 28.96 & 9.62 \\
            & S2 & 28.03 & 10.52 \\
            & S3 & 28.06 & 9.86 \\
            & \textit{Mean $\pm$ SD} & \textbf{28.35 $\pm$ 0.52} & \textbf{10.00 $\pm$ 0.47} \\
        \midrule
        \multirow{4}{*}{20}
            & S1 & 38.41 & 11.76 \\
            & S2 & 37.59 & 14.36 \\
            & S3 & 38.53 & 13.01 \\
            & \textit{Mean $\pm$ SD} & \textbf{38.18 $\pm$ 0.51} & \textbf{13.04 $\pm$ 1.30} \\
        \midrule
        \multirow{4}{*}{30}
            & S1 & 48.31 & 20.53\textsuperscript{*} \\
            & S2 & 50.22 & 27.15 \\
            & S3 & 49.65 & 19.65\textsuperscript{*} \\
            & \textit{Mean $\pm$ SD} & \textbf{49.40 $\pm$ 0.98} & \textbf{$>$ 20.0}\textsuperscript{\dag} \\
        \bottomrule
        \multicolumn{4}{l}{\footnotesize \textsuperscript{*}Prescribed termination threshold.} \\
        \multicolumn{4}{l}{\footnotesize \textsuperscript{\dag}Mean peak strain is omitted because S1 and S3 were intentionally terminated.} \\
    \end{tabular*}
\end{table}

The post-peak response also depended strongly on confinement. The unconfined curves exhibited an abrupt stress drop after the peak, whereas post-peak softening was much more gradual at \(\sigma_3=10\)~MPa. Under \(\sigma_3=20\)~MPa, the post-peak stress remained close to the peak capacity up to test termination. At \(\sigma_3=30\)~MPa, deviatoric stress continued to harden slowly with axial straining into a stable plastic flow plateau: the two replicate specimens halted near 20\% axial strain displayed no softening at termination (reaching $48.3$--$49.7$~MPa), while the specimen loaded continuously to 30\% strain attained its measured maximum deviatoric stress ($50.22$~MPa) at $27.15\%$ axial strain. Post-test visual inspection revealed pronounced surface cracking on the unconfined specimens, whereas no macroscopic surface cracks were observed on any confined specimen; instead, confined specimens primarily deformed via uniform barreling and lateral expansion. These observations confirm that confinement attenuated post-peak strain softening and promoted a brittle--ductile transition toward a more spatially distributed macroscopic deformation mode, consistent with confinement-driven pore compaction and delocalized flow in porous geomaterials~\cite{wong2012brittle}.

\begin{figure}[htbp]
    \centering
    \includegraphics[width=0.95\textwidth]{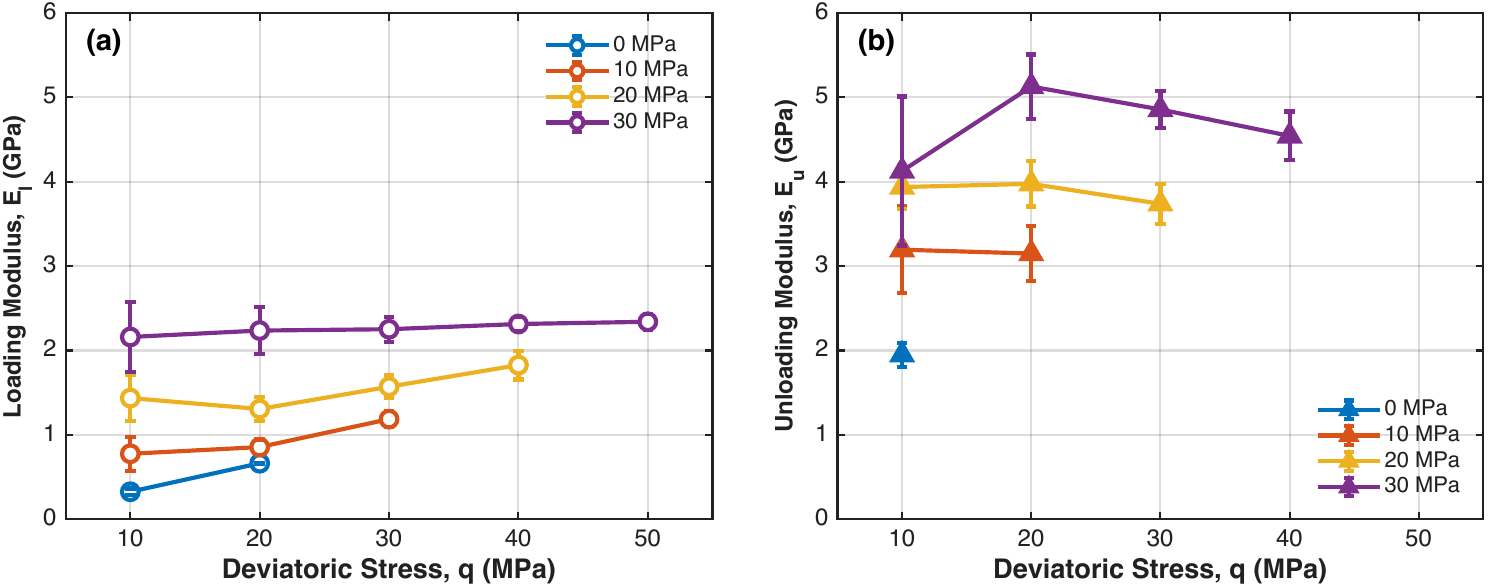}

    \caption{Axial modulus obtained from the loading (left) and unloading (right) branches of the cyclic triaxial tests.}
    \label{fig:stiffness}
\end{figure}

Figure~\ref{fig:stiffness} presents the evolution of the loading ($E_l$) and unloading ($E_u$) moduli across successive cycles. Across all testing conditions, the unloading modulus systematically exceeds the loading modulus. For instance, in unconfined specimens, the mean $E_u$ is approximately 1.95~GPa, which is three to six times higher than the mean $E_l$ of 0.33--0.66~GPa; this pronounced asymmetry persists under 30~MPa confinement, where mean $E_u$ reaches 4.13--5.13~GPa compared to mean $E_l$ of 2.16--2.34~GPa. As shown in Figure~\ref{fig:stiffness}, elevating confining pressure systematically stiffens both branches across all stress intervals. Within individual multi-cycle tests, $E_l$ fluctuates across cycles without a systematic degradation trend. Simultaneously, $E_u$ peaks early during the initial compaction cycles—reaching 3.19~GPa at 10~MPa, 3.98~GPa at 20~MPa, and 5.13~GPa at 30~MPa—and exhibits only a minor decrease during subsequent high-stress cycles, gently easing to 3.15, 3.74, and 4.54~GPa, respectively. This modest variation confirms that confinement effectively suppresses catastrophic modulus degradation driven by microcrack coalescence.

\subsubsection{Cyclic strain partitioning, hysteretic energy dissipation, and universal scaling laws}

\begin{figure}[htbp]
    \centering
    \includegraphics[width=0.95\textwidth]{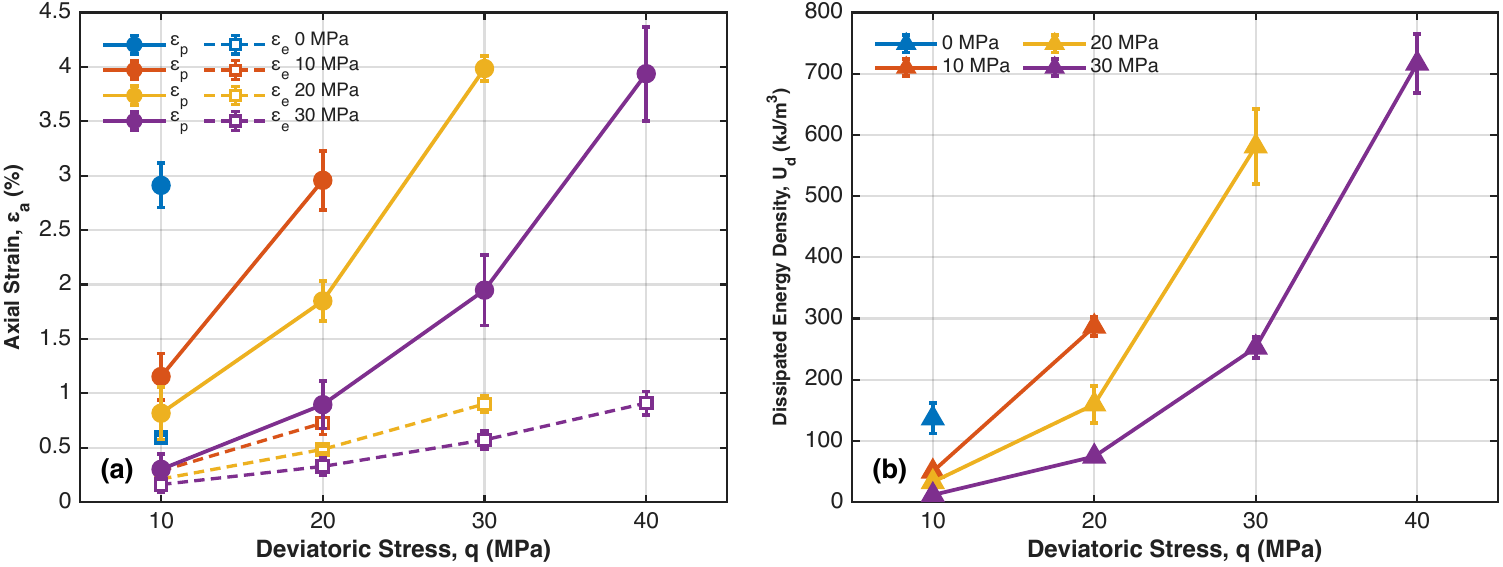}
    \caption{Cyclic deformation partitioning and energy dissipation versus deviatoric stress ($q$) under different confining pressures: (a) cumulative plastic strain ($\varepsilon_p$) and recoverable elastic strain ($\varepsilon_e$); (b) single-cycle dissipated energy density ($U_d$).}
    \label{fig:strain_partitioning_energy}
\end{figure}

Figure~\ref{fig:strain_partitioning_energy} illustrates the partitioning of axial strain into recoverable elastic strain ($\varepsilon_e$) and cumulative plastic strain ($\varepsilon_p$), alongside the single-cycle dissipated energy density ($U_d$). During initial low-amplitude cycles ($q = 10$~MPa), elastic recovery ($\varepsilon_e \approx 0.16\%$--$0.29\%$) and plastic accumulation ($\varepsilon_p \approx 0.30\%$--$1.15\%$) are comparable under confinement, whereas the unconfined core already accumulates $\varepsilon_p = 2.91\%$. As cyclic stress approaches peak capacity, plastic strain accelerates sharply—reaching $\sim 4.0\%$ at 20 and 30~MPa—and accounts for over 80\% of total deformation, while elastic recovery increases only modestly ($\varepsilon_e \le 0.91\%$). Concurrently, confining pressure markedly restrains both plastic strain accumulation and hysteretic dissipation at equivalent stress amplitudes: at $q = 10$~MPa, $\varepsilon_p$ drops from $2.91\%$ to $0.30\%$, and $U_d$ decreases from $136.8$ to $11.6~\mathrm{kJ/m^3}$ (Figure~\ref{fig:strain_partitioning_energy}b). At higher cyclic amplitudes, however, dissipated energy expands dramatically. At 30~MPa confinement and $q = 40$~MPa, per-cycle energy dissipation reaches $716.6~\mathrm{kJ/m^3}$, absorbing $\sim 87.5\%$ of the total cyclic work. This single-cycle absorption surpasses the total mechanical work required to fail unconfined specimens, yet the confined mortar accommodates it smoothly through plastic flow without cracking instability.

\begin{figure}[htbp]
    \centering
    \includegraphics[width=0.95\textwidth]{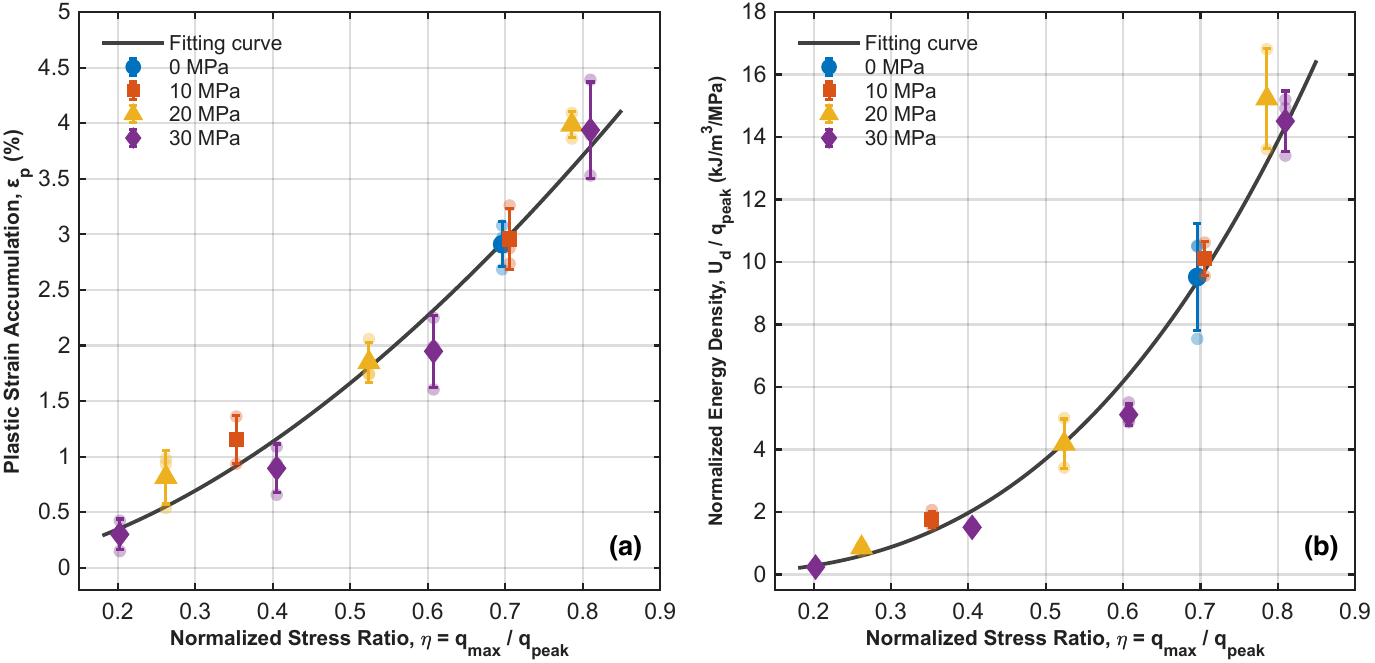}
    \caption{Master scaling laws of cyclic inelasticity across confining pressures: (a) plastic strain $\varepsilon_p$ versus stress ratio $\eta$; (b) normalized dissipated energy density $U_d / q_{\mathrm{peak}}$ versus $\eta$.}
    \label{fig:universal_scaling}
\end{figure}

To examine whether cyclic inelasticity obeys unified scaling relationships across confining pressures, the cumulative plastic strain, $\varepsilon_p$, and dissipated energy density, $U_d$, were normalized using the stress ratio, $\eta = q_{\max} / q_{\mathrm{peak}}$ (Figure~\ref{fig:universal_scaling}). Both quantities collapse tightly onto self-similar power-law master curves following Equations 1 and 2:
\begin{equation}
    \varepsilon_p = 5.43 \, \eta^{1.71} \quad (R^2 = 0.94)
    \label{eq:plastic_strain_scaling}
\end{equation}
\begin{equation}
    \frac{U_d}{q_{\mathrm{peak}}} = 26.0 \, \eta^{2.81} \quad (R^2 = 0.96)
    \label{eq:energy_scaling}
\end{equation}
where $\varepsilon_p$ is expressed in $\%$ and $U_d / q_{\mathrm{peak}}$ is expressed in $\mathrm{kJ/(m^3\cdot MPa)}$ (equivalent to $U_d / q_{\mathrm{peak}} = 0.026 \, \eta^{2.81}$ in dimensionless form, since $1~\mathrm{kJ/(m^3\cdot MPa)} = 10^{-3}$). As shown in Figure~\ref{fig:universal_scaling}, plastic strain accumulation and normalized energy dissipation both accelerate markedly once $\eta \gtrsim 0.6$, reflecting pervasive matrix yielding and grain-skeleton rearrangement preceding peak strength. Mechanistically, the near-cubic scaling of normalized energy dissipation ($U_d / q_{\mathrm{peak}} \propto \eta^{2.81}$) reflects the coupled product of cyclic stress height ($\sim \eta^1$) and non-linear plastic strain widening ($\sim \eta^{1.71}$), compounding into a rapid surge in mechanical damping capacity near peak capacity. The high correlation coefficients ($R^2 \ge 0.94$) confirm that the epoxy mortar maintains a self-similar deformation and energy dissipation mechanism across the entire confinement range.

\subsection{Peak-strength envelope and constitutive parameter evolution}
\label{sec:results_mohr_coulomb}

\begin{figure}[htbp]
    \centering
    \includegraphics[width=0.80\textwidth]{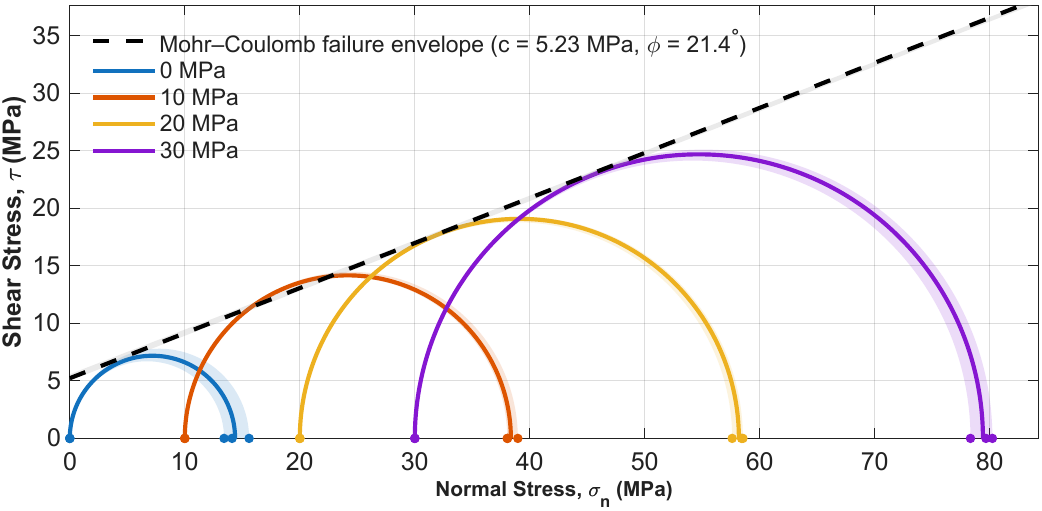}
    \caption{Mohr circles at peak stress and the fitted linear Mohr--Coulomb failure envelope.}
    \label{fig:mohr_coulomb_envelope}
\end{figure}

Peak shear stresses exhibit a robust linear dependence on confining pressure up to $30$~MPa. In Mohr stress space, the fitted linear Mohr--Coulomb failure envelope yields a cohesion ($c$) of 5.23~MPa and an internal friction angle ($\phi$) of 21.4$^\circ$ (\(R^2 = 0.998\), \(\mathrm{RMSE} = 1.15\)~MPa; Figure~\ref{fig:mohr_coulomb_envelope}).

\begin{figure}[htbp]
    \centering
    \includegraphics[width=0.95\textwidth]{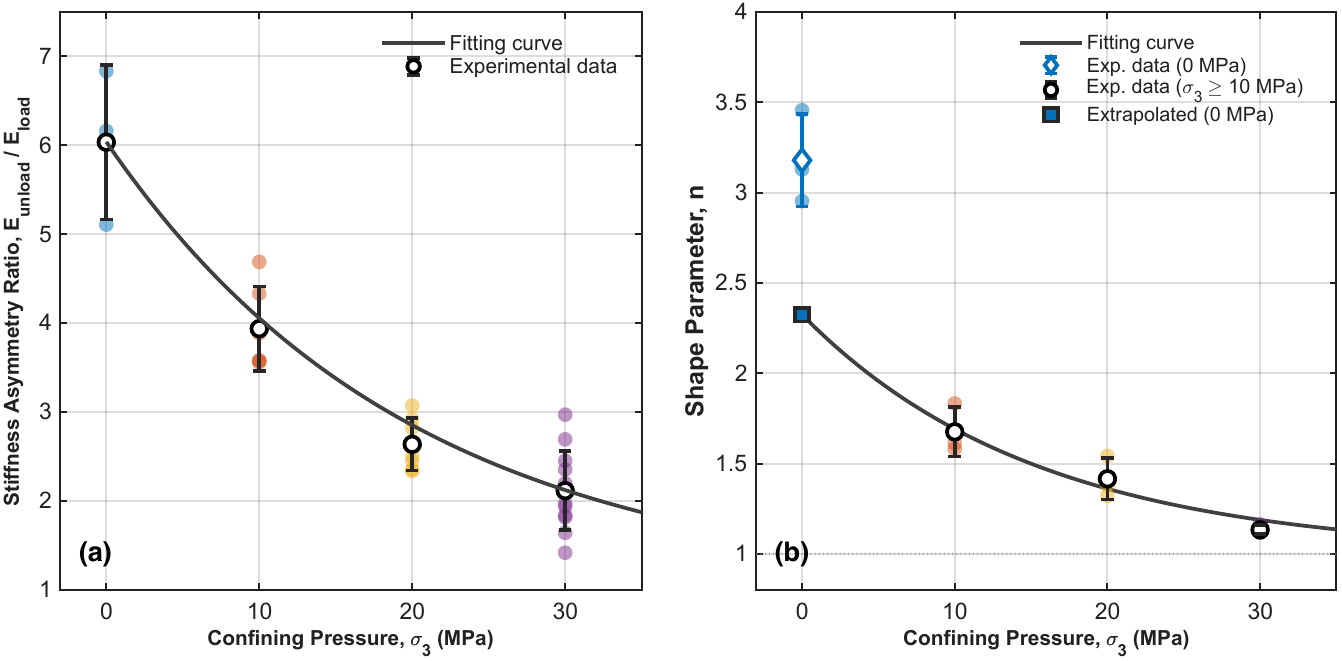}
    \caption{Evolution of constitutive parameters with confining pressure: (a) unloading-to-loading modulus ratio $E_u / E_l$; and (b) shape parameter $n(\sigma_3)$.}
    \label{fig:confinement_parameter_evolution}
\end{figure}

Beyond strength, confining pressure systematically governs the pre-peak modulus asymmetry and post-peak softening characteristics (Figure~\ref{fig:confinement_parameter_evolution}). The unloading-to-loading modulus ratio ($E_u / E_l$) reflects the proportion of irrecoverable plastic deformation accumulated relative to elastic recovery during unloading (Figure~\ref{fig:confinement_parameter_evolution}a). As confining pressure increases from $0$ to $30$~MPa, $E_u / E_l$ falls monotonically from $6.04 \pm 0.87$ to $2.12 \pm 0.44$, following an exponential decay:
\begin{equation}
    \frac{E_u}{E_l}(\sigma_3) = 1.0 + 5.04 \exp(-0.05\,\sigma_3) \quad (R^2 = 0.993)
    \label{eq:stiffness_ratio_decay}
\end{equation}
which approaches ideal elastic recovery ($E_u / E_l \to 1.0$) as $\sigma_3 \to \infty$. Physically, confinement closes micro-voids and tightens sand particle contacts, reducing irrecoverable plastic slip during loading much more strongly than it stiffens elastic recovery (raising $E_l$ by $\sim 6.6$-fold versus $\sim 2.3$-fold for $E_u$), thereby driving $E_u / E_l$ toward unity.

The transition from post-peak softening to ductile plateau flow is captured by the shape parameter $n(\sigma_3)$ (Figure~\ref{fig:confinement_parameter_evolution}b). Crucially, post-test visual and X-CT inspections confirm that the scanned confined specimens ($\sigma_3 = 10, 20, 30$~MPa) remain intact without macrocracks or localized shear planes (as detailed in Section~\ref{sec:xct_results}), yielding consistent plastic flow with $n$ decaying from $1.68 \pm 0.14$ to $1.13 \pm 0.03$. In contrast, the unconfined specimen ($\sigma_3 = 0$~MPa) fails by macroscopic shear fracturing (Section~\ref{sec:xct_shear_angle}); consequently, fitting the unconfined post-peak curve yields an elevated apparent shape parameter of $n = 3.18 \pm 0.26$, which reflects structural fracture rather than true material softening. To eliminate this crack-induced error, the confinement decay law shown in Equation 4 was calibrated across the crack-free confined specimens:
\begin{equation}
    n(\sigma_3) = 1.0 + 1.325 \exp(-0.065 \, \sigma_3) \quad (R^2 = 0.958)
    \label{eq:n_evolution}
\end{equation}
yielding $R^2 = 0.958$ against group means ($\mathrm{RMSE} = 0.045$). Extrapolating Eq.~\eqref{eq:n_evolution} to the unconfined boundary establishes a continuum baseline of $n(0) = 2.33$.

\subsection{Confinement-dependent stress--strain modeling and experimental validation}
\label{sec:constitutive_model}

To translate the observed geomechanical response into a predictive representation of the loading behavior, a confinement-dependent stress--strain model couples the Mohr--Coulomb failure envelope, peak strains, and the shape parameter $n(\sigma_3)$.

\subsubsection{Model formulation and parameter coupling}

First, peak deviatoric stress $q_{\mathrm{peak}}(\sigma_3)$ is determined by the Mohr--Coulomb envelope:
\begin{equation}
    q_{\mathrm{peak}}(\sigma_3) = \frac{2 c \cos\phi + 2 \sigma_3 \sin\phi}{1 - \sin\phi}
    \label{eq:model_qpeak}
\end{equation}
With $c = 5.23$~MPa and $\phi = 21.4^\circ$, Eq.~\eqref{eq:model_qpeak} predicts peak deviatoric stresses ($15.33$, $26.82$, $38.31$, and $49.80$~MPa at $\sigma_3 = 0, 10, 20,$ and $30$~MPa) matching experimental means within $6.7\%$ across all testing conditions (within $5.4\%$ across confined states and within $1.0\%$ at $20$ and $30$~MPa).

Second, the peak axial strain, $\varepsilon_{\mathrm{peak}}$, adopts the experimental values: $7.03\%$, $10.00\%$, and $13.04\%$ for $\sigma_3 = 0, 10,$ and $20$~MPa, respectively (Table~\ref{tab:triaxial_peak_results}). At $\sigma_3 = 30$~MPa, where the mortar enters a plastic plateau with $<0.9\%$ stress variation beyond $20\%$ strain, $\varepsilon_{\mathrm{peak}} = 20.00\%$ is selected.

Third, incorporating $n(\sigma_3)$ from Eq.~\eqref{eq:n_evolution}~\cite{popovics1973numerical,mander1988theoretical}, the confinement-dependent stress--strain model $q(\varepsilon_a)$ is formulated as:
\begin{equation}
    q(\varepsilon_a) = q_{\mathrm{peak}}(\sigma_3) \left[ \frac{n(\sigma_3) \left(\dfrac{\varepsilon_a}{\varepsilon_{\mathrm{peak}}}\right)}{n(\sigma_3) - 1 + \left(\dfrac{\varepsilon_a}{\varepsilon_{\mathrm{peak}}}\right)^{n(\sigma_3)}} \right]
    \label{eq:model_backbone}
\end{equation}

Eq.~\eqref{eq:model_backbone} satisfies $q(\varepsilon_{\mathrm{peak}}) = q_{\mathrm{peak}}$. With increasing confinement toward $30$~MPa ($n \to 1^+$), the formulation naturally recovers a horizontal plastic flow plateau without requiring piecewise yield criteria.

\subsubsection{Experimental validation}

\begin{figure}[htbp]
    \centering
    \includegraphics[width=0.90\textwidth]{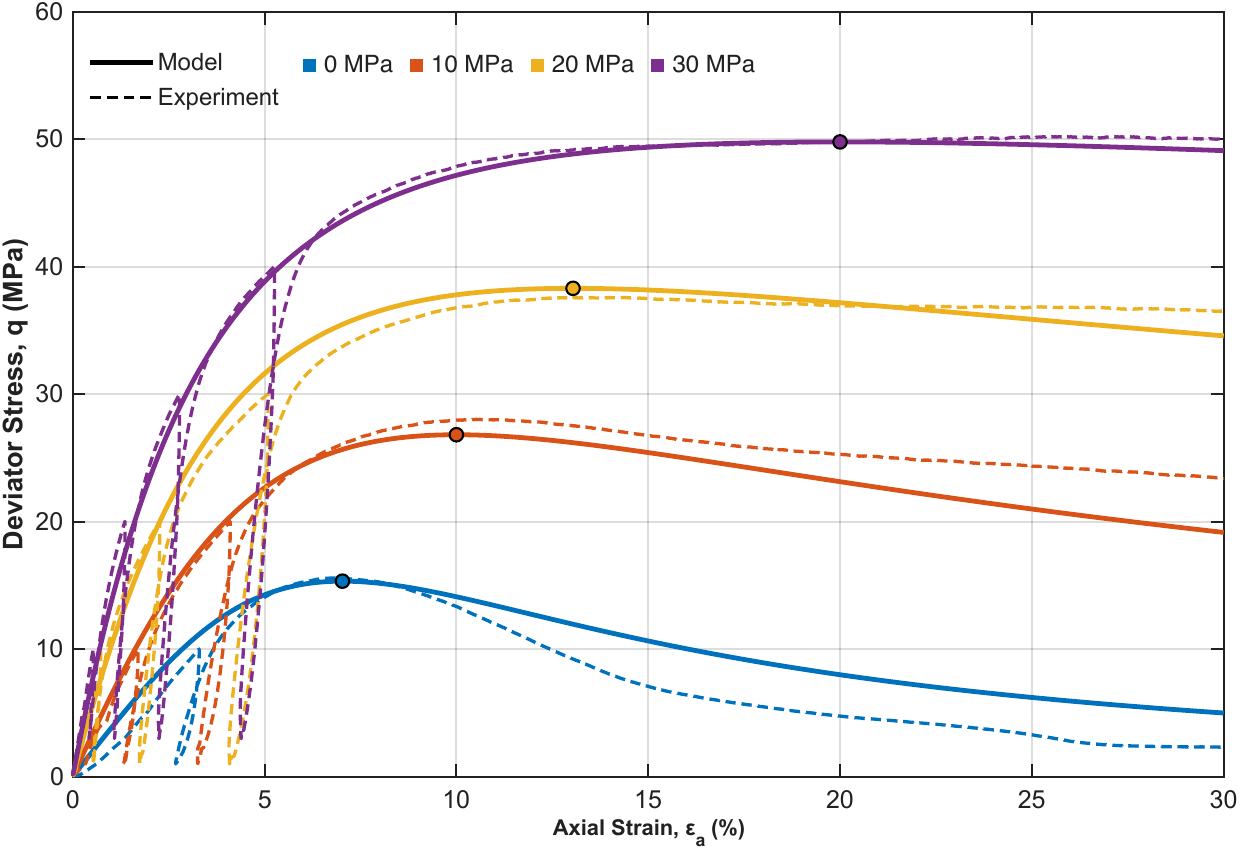}
    \caption{Validation of the confinement-dependent stress--strain model: model predictions (solid lines) versus experimental loading envelopes (dashed lines) across confining pressures.}
    \label{fig:constitutive_validation}
\end{figure}

Figure~\ref{fig:constitutive_validation} compares the predicted stress--strain curves with the experimental triaxial data. Compared with the experimental loading envelopes, the model accurately captures the pre-peak nonlinear hardening and peak deviatoric stress across all confining pressures ($R^2 = 0.876$ at $0$~MPa; $R^2 = 0.922$--$0.983$ at $10$--$30$~MPa). Under unconfined compression ($0$~MPa), the model matches the pre-peak response and peak strength; post-peak differences arise because the model uses the intrinsic softening baseline rather than fitting the crack-induced softening. Under confined conditions relevant to deep wellbore isolation ($10$--$30$~MPa), the model achieves excellent accuracy with an average $R^2 = 0.963$ ($\mathrm{RMSE} = 1.60$~MPa), smoothly capturing the transition from moderate strain softening to a ductile plastic flow plateau.

\subsection{X-ray computed tomography and pore-network characterization}
\label{sec:xct_results}

To inspect internal damage patterns, pore compaction, and post-yield sealing continuity, 3D X-ray computed tomography (X-CT) and pore-network modeling (OpenPNM) were performed on post-test specimens (Figures~\ref{fig:xct_slices}--\ref{fig:0mpa_shear_angle}). Characterization analyzed porosity $\phi_{\mathrm{XCT}}$ within a $20\times20\times20$~$\mathrm{mm^3}$ volume element and pore--throat topological metrics within a $5\times5\times5$~$\mathrm{mm^3}$ subvolume across the reference specimen, unconfined specimen ($0$~MPa), and confined specimens ($\sigma_3 = 10, 20, 30$~MPa).

\subsubsection{Cross-sectional slice observations and 3D pore-network architecture}

\begin{figure}[htbp]
    \centering
    \includegraphics[width=0.75\textwidth]{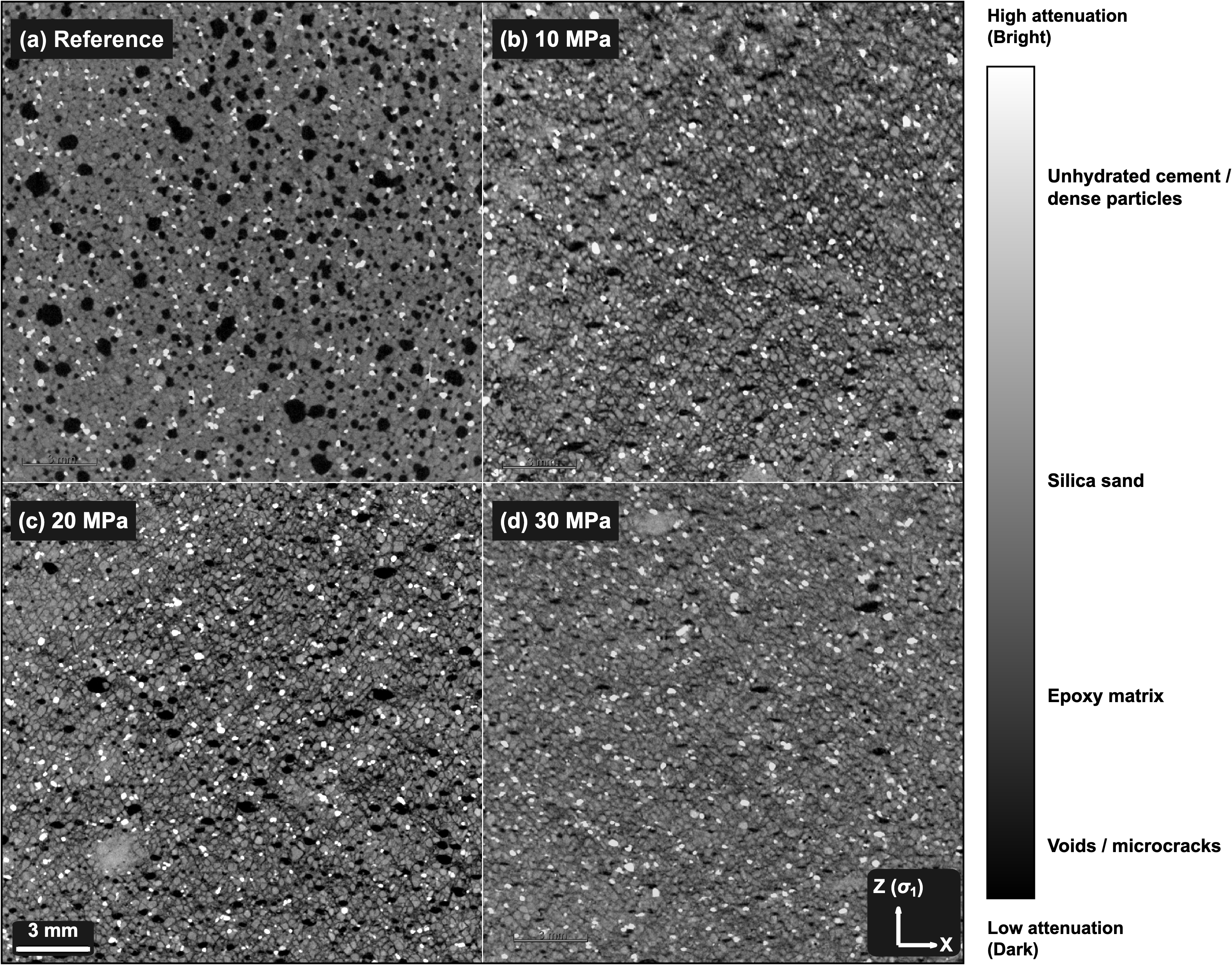}
    \caption{X-CT slices across confinement states: (a) reference; (b) $\sigma_3 = 10$~MPa; (c) $\sigma_3 = 20$~MPa; and (d) $\sigma_3 = 30$~MPa.}
    \label{fig:xct_slices}
\end{figure}

Figure~\ref{fig:xct_slices} compares the X-CT slice of the unloaded reference specimen with those of confined specimens loaded to $30\%$ axial strain ($\sigma_3 = 10$--$30$~MPa). Despite extreme axial shortening, none of the scanned confined specimens (Figures~\ref{fig:xct_slices}b--d) exhibit macro cracks or splitting fractures, confirming ductile matrix integrity. Instead, initial pores undergo progressive flattening perpendicular to the axial loading axis ($\sigma_1$). Concurrently, visible pores decrease markedly from $10$ to $20$~MPa, and by $30$~MPa the cross-section is virtually pore-free, demonstrating plastic compaction and pore closure under high confinement.

\begin{figure}[htbp]
    \centering
    \includegraphics[width=0.75\textwidth]{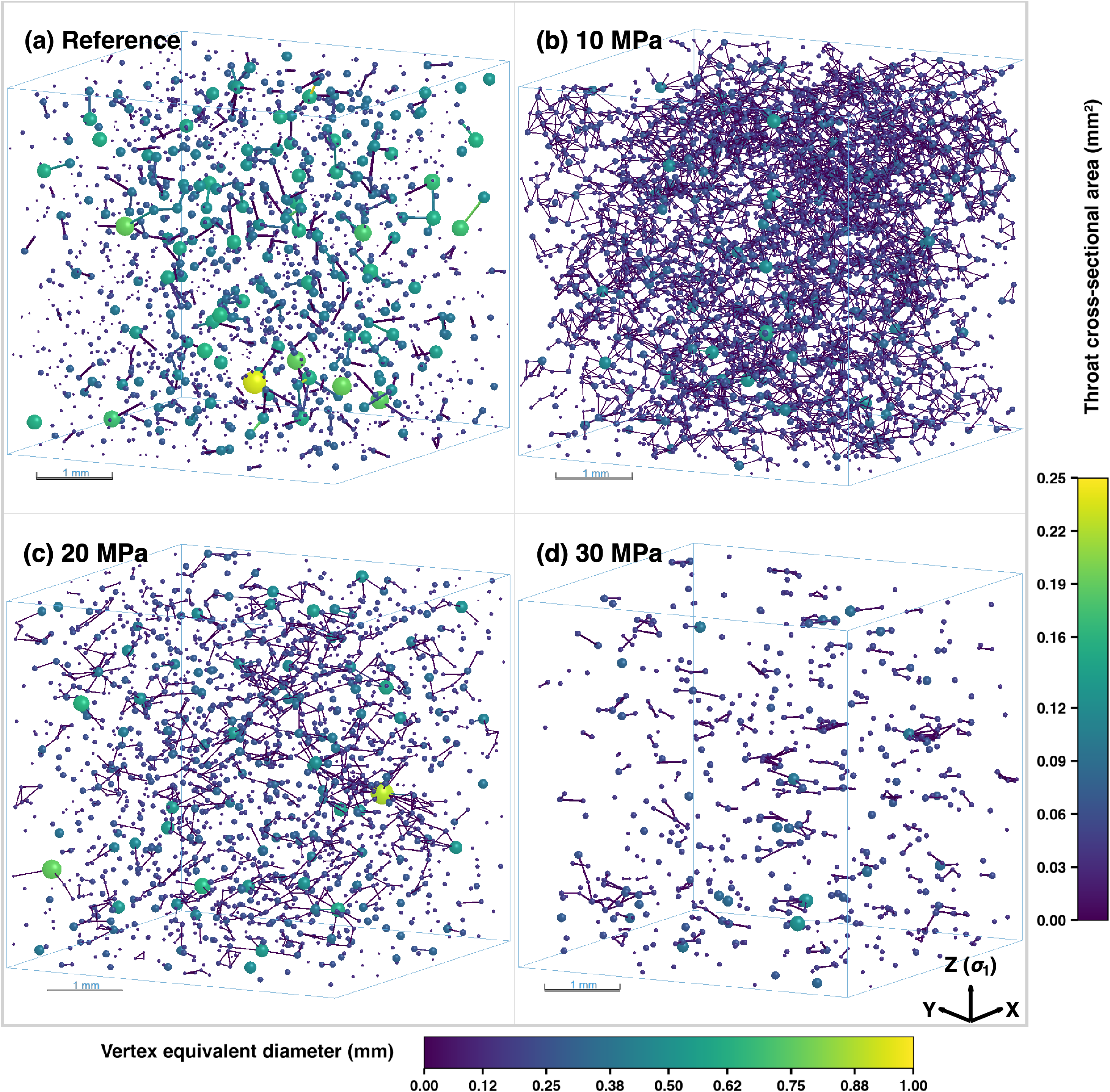}
    \caption{3D pore-network architectures: (a) reference; (b) $\sigma_3 = 10$~MPa; (c) $\sigma_3 = 20$~MPa; and (d) $\sigma_3 = 30$~MPa.}
    \label{fig:xct_void_network}
\end{figure}

Figure~\ref{fig:xct_void_network} illustrates the evolution of 3D pore--throat networks under different confining pressures. The reference specimen (Figure~\ref{fig:xct_void_network}a) consists mainly of isolated pores with few connecting throats. At $\sigma_3 = 10$~MPa (Figure~\ref{fig:xct_void_network}b), shear deformation generates microcracks connecting adjacent pores, forming a dense, highly interconnected pore--throat network. At $\sigma_3 = 20$~MPa (Figure~\ref{fig:xct_void_network}c), elevated confining pressure compresses pore throats, significantly reducing pore volume and network connectivity relative to the $10$~MPa state. At $\sigma_3 = 30$~MPa (Figure~\ref{fig:xct_void_network}d), strong triaxial compaction closes the majority of throats, reducing total pore count by $63.6\%$ relative to the reference specimen.

\subsubsection{Porosity compaction and pore--throat count evolution}

\begin{figure}[htbp]
    \centering
    \includegraphics[width=0.78\textwidth]{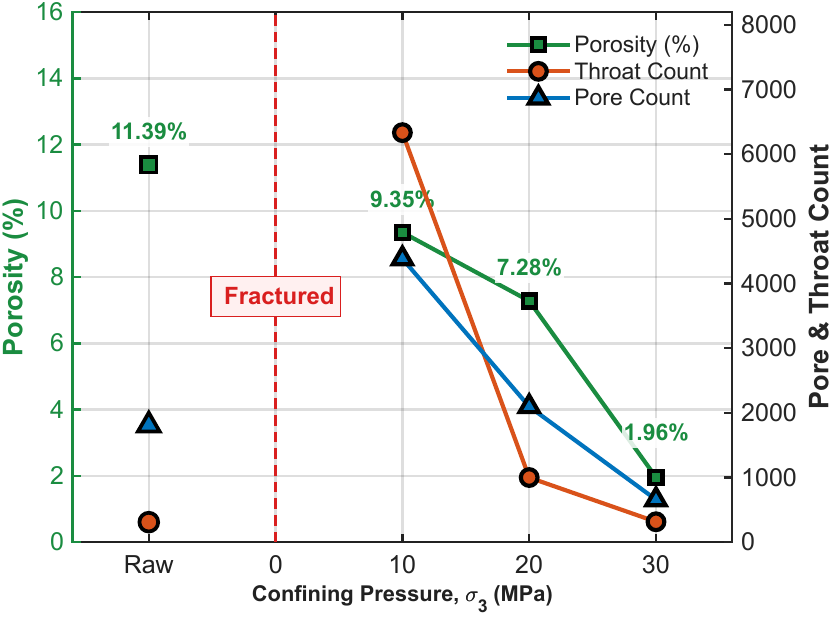}
    \caption{Evolution of porosity $\phi_{\mathrm{XCT}}$ alongside pore and throat counts.}
    \label{fig:void_ratio_counts}
\end{figure}

Figure~\ref{fig:void_ratio_counts} illustrates the evolution of porosity $\phi_{\mathrm{XCT}}$ and pore--throat counts across confining pressures. Compared with the reference specimen ($\phi_{\mathrm{XCT}} = 11.39\%$), the porosity of confined specimens decreases with confining pressure: $9.35\%$ at $10$~MPa, $7.28\%$ at $20$~MPa, and drops to $1.96\%$ at $30$~MPa---representing an $82.8\%$ pore-volume reduction. This indicates that plastic flow up to $30\%$ axial strain is predominantly accommodated by pore compaction rather than macroscopic cracking.

Pore and throat counts reflect the damage evolution under confinement. At $\sigma_3 = 10$~MPa, shear-induced microcracks increase the throat count to $6{,}334$ and pore count to $4{,}385$. As confining pressure rises to $20$ and $30$~MPa, confinement suppresses microcracking and closes channels: throat count drops by $84.2\%$ to $1{,}000$ at $20$~MPa and further to $316$ at $30$~MPa ($95.0\%$ below the $10$~MPa peak). At $30$~MPa, pore count falls to $658$ ($63.6\%$ below the reference specimen), quantitatively confirming that high confinement compacts the internal structure denser than the reference specimen.

\subsubsection{Pore morphology evolution and network de-percolation}

\begin{figure}[htbp]
    \centering
    \includegraphics[width=0.78\textwidth]{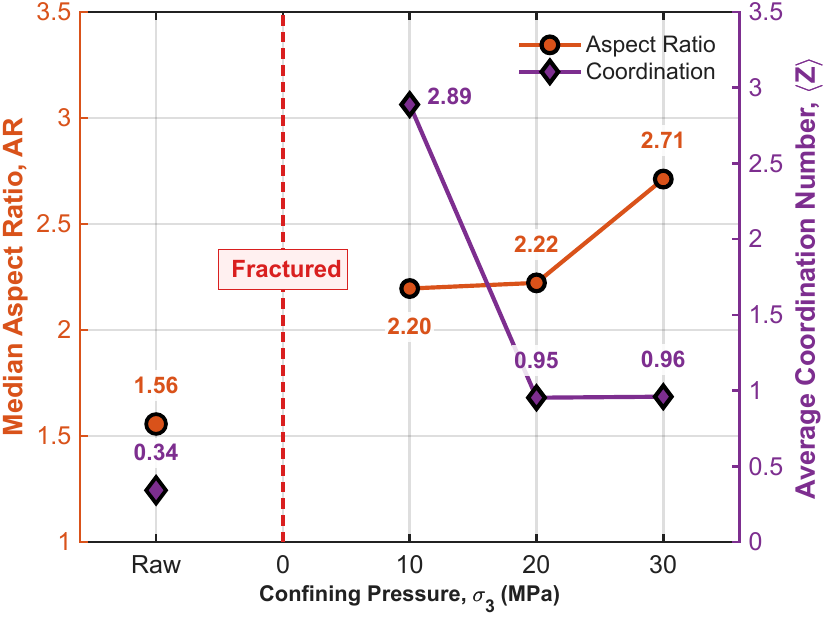}
    \caption{Evolution of pore morphology and network connectivity: median aspect ratio ($AR$) and average coordination number ($\langle Z \rangle$).}
    \label{fig:pore_morphology_coordination}
\end{figure}

Figure~\ref{fig:pore_morphology_coordination} quantifies pore deformation and network connectivity. The median pore aspect ratio ($AR = a/c$) increases from $1.56$ (reference specimen) to $2.20$ ($10$~MPa), $2.22$ ($20$~MPa), and $2.71$ ($30$~MPa), indicating that initially rounded pores are progressively flattened into disk-like shapes by axial compression.

Pore connectivity is quantified by the average coordination number $\langle Z \rangle$ (throats per pore). The reference specimen exhibits $\langle Z \rangle = 0.34$, indicating that most initial pores are isolated. At $\sigma_3 = 10$~MPa, microcracking surges $\langle Z \rangle$ to a peak of $2.89$, establishing an interconnected 3D pore network. At higher confining pressures, however, throat closure decreases connectivity: $\langle Z \rangle$ drops to $0.95$ at $20$~MPa and $0.96$ at $30$~MPa. In 3D percolation theory, continuous flow pathways require a critical coordination number threshold of $\langle Z \rangle_c \approx 1.5$ for 3D pore networks~\cite{bernabe2010permeability} (lattice-dependent $1.4$--$2.4$~\cite{stauffer1994percolation}). Values of $\langle Z \rangle < 1.0$ at $\sigma_3 \ge 20$~MPa fall well below this threshold and indicate effective hydraulic de-percolation, largely isolating residual pores and suppressing continuous leakage pathways.

\subsubsection{Throat cross-sectional area reduction versus invariant throat length}
\label{sec:xct_throat_capacity}

\begin{figure}[htbp]
    \centering
    \includegraphics[width=0.70\textwidth]{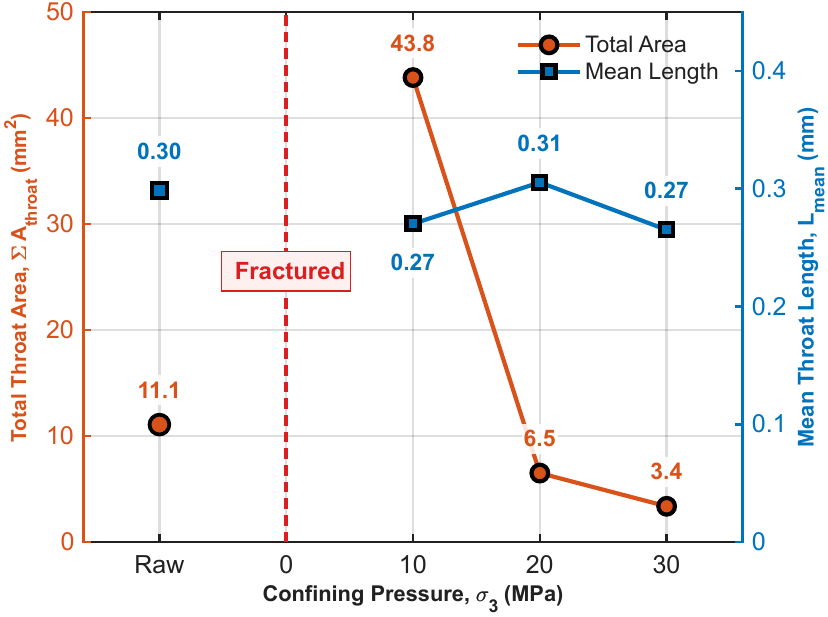}
    \caption{Evolution of throat dimensions with confining pressure: total throat cross-sectional area ($\sum A_{\mathrm{th}}$) and mean throat length ($L_{\mathrm{mean}}$).}
    \label{fig:throat_area_length}
\end{figure}

Figure~\ref{fig:throat_area_length} evaluates the throat dimensions that govern fluid conductivity. Total throat cross-sectional area ($\sum A_{\mathrm{th}}$) reaches $43.81~\mathrm{mm^2}$ at $10$~MPa due to microcracks, but decreases sharply under higher confinement to $6.52~\mathrm{mm^2}$ at $20$~MPa and $3.38~\mathrm{mm^2}$ at $30$~MPa, representing a $69.5\%$ reduction relative to the unloaded reference specimen ($11.09~\mathrm{mm^2}$).

In contrast, mean throat length remains essentially constant across all confinement states: $L_{\mathrm{mean}} = 0.299$~mm (reference specimen), $0.270$~mm ($10$~MPa), $0.305$~mm ($20$~MPa), and $0.265$~mm ($30$~MPa), averaging $0.285 \pm 0.020$~mm. Because pore throats represent intergranular channels whose spacing is controlled by the dominant F50 sand grain size ($d_{50} \approx 0.30$--$0.425$~mm, comprising $80\%$ of solid aggregates), the lack of crushing sand in 2D CT also indicates that the granular skeleton remained intact. Thus, wellbore permeability reduction under high confinement is governed predominantly by throat closure rather than changes in throat length.

\subsubsection{Unconfined shear failure angle and crack orientation}
\label{sec:xct_shear_angle}

\begin{figure}[htbp]
    \centering
    \includegraphics[width=0.78\textwidth]{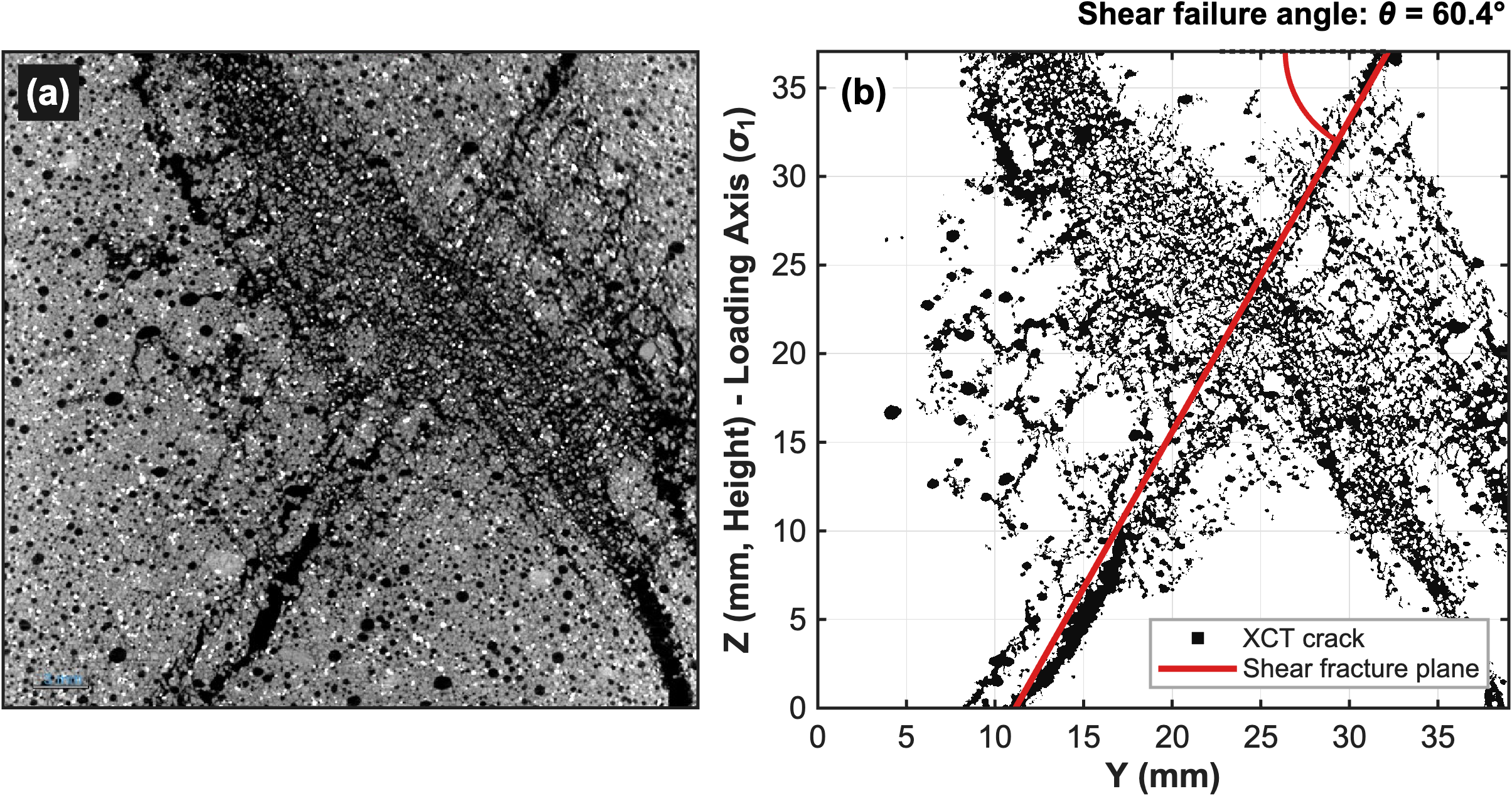}
    \caption{Unconfined (0 MPa) shear failure angle determination from true-dip X-CT cross-section: (a) grayscale slice; (b) registered binary crack map with linear fit of the primary shear plane.}
    \label{fig:0mpa_shear_angle}
\end{figure}

Under unconfined compression ($\sigma_3 = 0$~MPa), the specimen failed by brittle shear crack. To quantify the failure orientation, 3D surface mesh fitting was applied to the segmented fracture volume, and a 2D slice was extracted along the true dip orientation of the primary fracture (Figure~\ref{fig:0mpa_shear_angle}).

As shown in the grayscale slice (Figure~\ref{fig:0mpa_shear_angle}a) and crack map (Figure~\ref{fig:0mpa_shear_angle}b), a continuous shear fracture extends through the full specimen height. Linear fitting along this plane gives a true shear failure angle of $\theta = 60.4^\circ$ relative to the horizontal plane, with multiple fracture planes across the specimen spanning $60.4^\circ$--$63.2^\circ$ (mean $62.2^\circ$).

According to classical Mohr--Coulomb theory, the theoretical failure angle relates to the internal friction angle via $\theta_{\mathrm{MC}} = 45^\circ + \phi/2 = 55.7^\circ$. The measured failure angle exceeds this prediction by $4.7^\circ$. This positive deviation is primarily attributed to two factors: (1) end-platen friction, where friction between the specimen ends and rigid loading platens restricts lateral expansion, forcing the shear fracture to steepen toward the vertical axis~\cite{hawkes1970uniaxial,peng1972crack,chen2024experimental}; and (2) unconfined strain localization, where the absence of lateral confinement combined with material heterogeneity promotes localized shear along a steeper trajectory~\cite{rudnicki1975conditions,desrues2004strain,munoz2017specimen}. Under triaxial confinement ($\sigma_3 \ge 10$~MPa), this localized shear mode is completely suppressed, transitioning into full-field ductile flow (Figures~\ref{fig:xct_slices}--\ref{fig:xct_void_network}).

\FloatBarrier

\section{Discussion}
\label{sec:discussion}

Integrating triaxial testing with 3D X-CT observations, this section discusses the underlying deformation, failure, and sealing mechanisms of the low-modulus epoxy mortar evaluated in this study.

\subsection{Deformation and failure mechanisms compared with conventional Portland well cement}

Conventional Class G and ordinary Portland well cements are brittle porous solids built on a calcium--silicate--hydrate (C--S--H) framework~\cite{nelson2006well}. Under unconfined and triaxial compression, microcracks rapidly initiate and coalesce at low axial strains (typically $\sim 0.5\%$--$2.5\%$), culminating in brittle axial splitting or shear faulting~\cite{lima2022mechanical,sakai2016triaxial,yousuf2021comprehensive}; even under confining pressures of $20$--$30$~MPa, although controlled internal porosity can modestly enhance deformability in confined completion cement~\cite{he2022mechanism}, hardened Portland cement can still suffer abrupt post-peak stress drop and macroscopic shear failure~\cite{lima2022mechanical,sakai2016triaxial}. By contrast, the low-modulus epoxy mortar examined here sustains extreme axial strains of $20\%$--$30\%$ under $10$--$30$~MPa confinement and deviatoric stresses approaching $50$~MPa without macroscopic cracking or strain-softening collapse (Figure~\ref{fig:triaxial_test}), exhibiting a continuous ductile response fundamentally distinct from brittle cement.

Taken together with the absence of continuous macrocracks in X-CT results (Figure~\ref{fig:xct_slices}), the invariant mean throat length (Section~\ref{sec:xct_throat_capacity}), and stable unloading modulus (Figure~\ref{fig:stiffness}), this large-deformation capability can be inferred to arise from intergranular contact-stress buffering by the low-modulus epoxy matrix: while confinement suppresses particle disengagement and splitting, the yielded polymer binder and the encased F50 silica sand skeleton accommodate large strains through cooperative, distributed deformation rather than the localized brittle splitting typical of conventional hydrated cement-based composites.

\subsection{Mechanical significance of cyclic modulus stability and hysteretic energy dissipation}

Field wellbores frequently experience cyclic loading from injection--production pressure fluctuations and fault or casing movements. Under these conditions, conventional brittle cement-based composites often suffer modulus degradation, microcrack accumulation, and interfacial debonding~\cite{bois2011prevent,lecampion2011interface,li2021damage,leng_exploring_2024,wang2024experimental}.
The cyclic triaxial results in Section~\ref{sec:triaxial_response} show that under confining pressures of $10$--$30$~MPa, the mortar maintains a stable unloading modulus $E_u$ even at cyclic stress amplitudes up to $40$~MPa. Meanwhile, the modulus ratio $E_u / E_l$ decreases exponentially with confinement (Figure~\ref{fig:confinement_parameter_evolution}a), confirming that confinement suppresses inter-granular sliding and microcrack growth. In addition, the hysteretic energy dissipation per cycle follows a power-law relationship with the stress ratio $\eta$ (Equations~\eqref{eq:plastic_strain_scaling}--\eqref{eq:energy_scaling}), demonstrating that the material absorbs and dissipates substantial mechanical energy through plastic deformation without forming continuous macrocracks. Together, these features indicate good resistance to cyclic downhole stresses, although long-term behavior under high-frequency fatigue and severe thermal cycling requires further investigation.

\subsection{Pore structure evolution and sealing potential under confining pressure}

For a wellbore isolation barrier, large deformability must be achieved without creating continuous leakage pathways~\cite{norsok_d010_2013,aslani_additive_2022}. Under low confinement ($\sigma_3 = 10$~MPa), shear loading induces localized microcracking, which increases pore connections and drives the average coordination number to a peak of $\langle Z \rangle = 2.89$. Under higher confinement ($\sigma_3 \ge 20$~MPa), confining pressure suppresses microcracking and compresses pore throats, causing $\langle Z \rangle$ to drop to $0.95$--$0.96$, highlighting the strong coupling between internal pore structure and triaxial mechanical response, a behavior similarly documented in porous cement-based composites~\cite{wu2024mechanism}.

According to 3D percolation theory, the critical coordination number for a continuous connected network is $\langle Z \rangle_c \approx 1.5$ for 3D pore networks~\cite{bernabe2010permeability} (lattice-dependent $1.4$--$2.4$~\cite{stauffer1994percolation}). Under $\sigma_3 \ge 20$~MPa, $\langle Z \rangle$ falls well below this threshold. This indicates that under deep wellbore confining pressures, large deformation does not create continuous leakage fractures. Instead, the closure of pore throats disconnects the pore network, demonstrating good potential for subsurface sealing, consistent with $\mu$-XCT investigations showing that pore blocking within polymer-modified mortars effectively impedes fluid penetration~\cite{peng2020insitu}. This trend aligns with coupled triaxial and X-CT investigations on porous geomaterials demonstrating that confinement-induced ductile compaction can reduce fluid permeability by an order of magnitude~\cite{sari2022brittle}. It should be noted that the present microstructural analysis is based on post-test X-CT images with a voxel size of $18.75~\mu\text{m}$, and direct fluid permeability testing under triaxial mechanical loading is needed to further confirm the hydraulic sealing performance.

\subsection{Engineering implications, limitations, and future research needs}

While this study demonstrates excellent ductile behavior and pore-throat closure in low-modulus epoxy mortar under confining pressure, several practical issues must be addressed before field application in wellbore plugging and abandonment (P\&A) or CCS sealing. First, the material requires sufficient confining pressure to exhibit ductile behavior; under zero or low confinement, brittle shear failure remains a risk, meaning that the critical safe confining pressure for shallow wellbore intervals needs to be established. Second, slurry placement and curing require careful control. The neat epoxy has a short working time, requiring retarders or latent curing systems to regulate gelation for deep-well pumping~\cite{leng_exploring_2024,lv2026high}. Furthermore, curing exotherm and chemical/thermal shrinkage in large-volume epoxy plugs require careful thermal management and field monitoring~\cite{lorenz2022characterization,chukwuemeka2023comprehensive}. Finally, although post-test X-CT indicates throat closure, direct fluid permeability measurements are needed to confirm hydraulic sealing. In addition, because downhole environments involve elevated reservoir temperatures, thermal cycling, and supercritical $\text{CO}_2$/brine exposure, the long-term chemical and thermal durability of the cured resin warrants systematic investigation prior to field scale-up~\cite{vralstad2019plug,khalifeh2020types,kamali_bonding_2022,chukwuemeka2023comprehensive}.

From a constitutive modeling perspective, the confinement-dependent Popovics--Mander formulation in Section~\ref{sec:constitutive_model} accurately captures the monotonic loading envelopes, but as a one-dimensional total-strain backbone model it does not explicitly describe cyclic unloading--reloading modulus asymmetry ($E_u > E_l$), hysteretic energy dissipation ($U_d$), or general multi-axial stress paths. In future work, the cyclic triaxial dataset established here will be utilized to formulate and calibrate a full three-dimensional incremental elastoplastic--viscoplastic constitutive model---incorporating Eq.~\eqref{eq:model_backbone} as an evolving yield surface together with overstress viscoplastic flow and cyclic hardening/hysteresis---for finite-element wellbore integrity simulations~\cite{hu2017role} under repeated downhole loading.

\section{Conclusions}
\label{sec:conclusions}

Through triaxial testing ($0$--$30$~MPa), 3D X-ray computed tomography, pore-network modeling, and confinement-dependent stress--strain modeling, this study systematically characterized the mechanical behavior and internal pore structure evolution of a low-modulus epoxy mortar under different confining pressures. The main conclusions are summarized as follows:

\begin{enumerate}[label=(\arabic*)]
    \item \textbf{Confinement-controlled brittle-to-ductile transition.} Under unconfined compression ($0$~MPa), the mortar fails by brittle shear cracking with a peak deviatoric stress of $14.37 \pm 1.11$~MPa and a failure strain of $7.03 \pm 0.27\%$. Under triaxial confinement ($10$--$30$~MPa), failure transitions to continuous plastic flow without strain softening, sustaining deviatoric stresses up to $49.40 \pm 0.98$~MPa and axial strains up to $30\%$ at $30$~MPa without macroscopic crack formation.

    \item \textbf{Cyclic modulus stability and power-law energy dissipation.} Under confined cyclic loading, the unloading modulus remains stable ($E_u = 3.15$--$5.13$~GPa), and the modulus ratio $E_u / E_l$ decays exponentially with confining pressure from $6.04 \pm 0.87$ to $2.12 \pm 0.44$. Both cumulative residual strain and per-cycle hysteretic energy dissipation follow universal power-law relationships governed by the normalized stress ratio $\eta$, demonstrating substantial mechanical energy dissipation through ductile deformation without fatigue-induced modulus collapse.

    \item \textbf{Pore structure evolution and throat closure.} At low confining pressure ($10$~MPa), shear deformation induces microcracks that increase pore connectivity ($\langle Z \rangle = 2.89$). At higher confining pressures ($\ge 20$~MPa), confinement compacts porosity from $11.39\%$ (unloaded state) to $1.96\%$ ($30$~MPa), reduces total throat cross-sectional area by $69.5\%$ relative to the unloaded state, and drives $\langle Z \rangle$ down to $0.95$--$0.96$. Meanwhile, the mean throat length remains stable at $0.27$--$0.31$~mm across all confinement states, demonstrating that channel closure is governed predominantly by throat compression rather than channel length changes.

    \item \textbf{Confinement-dependent stress--strain model.} A confinement-dependent stress--strain model incorporating the linear Mohr--Coulomb envelope ($c = 5.23$~MPa, $\phi = 21.4^\circ$) and an exponentially decaying shape parameter $n(\sigma_3)$ accurately captures the monotonic loading behavior (average $R^2 = 0.963$, $\mathrm{RMSE} = 1.60$~MPa across confined loading envelopes). The model successfully reproduces both the unconfined pre-peak response and the continuous ductile flow plateaus across $10$--$30$~MPa confinement, providing an empirical loading backbone that establishes a foundation for future three-dimensional elastoplastic--viscoplastic wellbore modeling.
\end{enumerate}

\section*{CRediT authorship contribution statement}
\textbf{Geng Niu:} Writing -- original draft, Investigation, Formal analysis, Data curation, Conceptualization.
\textbf{Manolis Veveakis:} Writing -- review \& editing, Supervision, Methodology, Funding acquisition, Conceptualization.
\textbf{Laura E. Dalton:} Writing -- review \& editing, Supervision, Methodology, Funding acquisition, Conceptualization.

\section*{Declaration of competing interest}
The authors declare that they have no known competing financial interests or personal relationships that could have appeared to influence the work reported in this paper.

\section*{Acknowledgements}
This work was partially supported by the U.S. National Science Foundation (NSF Project No.\ CMMI-2332069).

\section*{Data availability}
Data will be made available on request.

\bibliographystyle{elsarticle-num}
\bibliography{references_arxiv}

\end{document}